\documentclass[11pt]{article}

\usepackage[T1]{fontenc}
\usepackage[utf8]{inputenc}
\usepackage{lmodern}
\usepackage{amsmath,amssymb,amsthm}
\usepackage{graphicx}
\usepackage{float}
\usepackage{bm}
\usepackage{booktabs}
\usepackage{microtype}
\usepackage[margin=1in]{geometry}
\usepackage[numbers,sort&compress]{natbib}
\usepackage{hyperref}
\usepackage[capitalise,noabbrev]{cleveref}
\usepackage{xcolor}
\usepackage{url}

\hypersetup{
    colorlinks=true,
    linkcolor=blue,
    citecolor=blue,
    urlcolor=blue,
    pdftitle={},
    pdfauthor={Takumi Sakaguchi and Michikazu Kobayashi}
}

\title{
Two-stage defect-density response in a generalized complex Ginzburg-Landau equation
}

\author{
Takumi Sakaguchi\\
School of Engineering Science, Kochi University of Technology\\
\texttt{295095s@gs.kochi-tech.ac.jp}
\and
Michikazu Kobayashi\thanks{Corresponding author: \texttt{kobayashi.michikazu@kochi-tech.ac.jp}}\\
School of Engineering Science, Kochi University of Technology\\
\texttt{kobayashi.michikazu@kochi-tech.ac.jp}
}

\date{}

\begin{document}

\maketitle

\begin{abstract}
We show numerically that increasing the nonlinear frequency shift $b$ can reduce the mean defect density in a one-dimensional complex Ginzburg--Landau equation with spatial Fourier multiplier $-|k|^\sigma$.
In simulations from random initial conditions, we identify defects by low local intensity and a large phase difference between neighboring sites.
At $\sigma=2$, the density generally increases with $b$.
Near and above the biharmonic order $\sigma=4$, the density rises in two stages while the uniform oscillation remains linearly stable at every nonzero wave number.
At $\sigma=4.8$, the density decreases between the two rises.
Extended domains of weakly modulated intensity persist in this intermediate regime and largely disappear as the density rises again.
Calculations of constrained kink--antikink energies reveal a repulsive interval already at $\sigma=2.1$, where the second rise is indistinct.
A model with quartic gradient energy also exhibits a two-stage response, although its stationary compact kinks attract when their cores overlap and exert no force otherwise.
Static kink--antikink repulsion alone therefore cannot explain the two-stage density response.
\end{abstract}

\noindent\textbf{Keywords:} 

\section{Introduction}
\label{sec:introduction}

The spatial extent of asynchronous motion and the number of localized defects describe different aspects of disorder in an oscillatory medium.
In the classical Kuramoto model, globally coupled oscillators with different natural frequencies can synchronize partially. Some lock to a common frequency while others drift \cite{Kuramoto1975,AcebronEtAl2005}.
With spatial coupling, even identical oscillators can separate into domains of locked and drifting motion.
Kuramoto and Battogtokh \cite{KuramotoBattogtokh2002} observed this separation on a ring with nonlocal coupling.
Abrams and Strogatz \cite{AbramsStrogatz2004} called the resulting pattern a \emph{chimera state} and traced its emergence to a bifurcation of a spatially modulated drift state.

One way to follow a chimera transition is to measure how much of the system is asynchronous.
In a one-dimensional array, Kawase and Uchida \cite{KawaseUchida2019} used phase differences between neighbors to distinguish asynchronous sites from synchronized regions and traveling waves.
They characterized the onset of a multichimera state through the fraction of asynchronous sites and the gaps between them in space and time.
The fraction of incoherent sites can vary nonmonotonically with the phase lag. In a ring with repulsive coupling, Li and Uchida \cite{LiUchida2021} found that a multichimera state disappeared and then reappeared as the lag increased.
Order and disorder can also coexist on different spatial scales.
In a three-component reaction--diffusion system, Yakupov et al.~\cite{YakupovEtAl2025} described \emph{shadowed waves}, in which a large-scale pattern emerges against a disordered background.

In continuous media, the local oscillation frequency can depend on the amplitude.
The complex Ginzburg--Landau equation (CGLE) describes how amplitude and phase evolve together \cite{AransonKramer2002}.
When the amplitude remains nearly uniform, a phase equation can capture even irregular dynamics.
For example, just beyond the Benjamin--Feir instability in a dispersive CGLE, long-wavelength phase modulations can obey the Kuramoto--Sivashinsky equation \cite{vanBaalen2004}.
Two coupled Kuramoto--Sivashinsky fields can themselves synchronize while their common dynamics remains chaotic \cite{AhlersPikovsky2002}.

Kuramoto and Battogtokh \cite{KuramotoBattogtokh2002} observed a chimera both in a CGLE with weak nonlocal coupling and in its phase reduction.
In their CGLE simulations, finite perturbations produced this pattern even though the uniform oscillation was linearly stable.
At strong nonlocal coupling, Sethia et al.~\cite{SethiaEtAl2013} observed amplitude dips that appeared and disappeared within the phase-incoherent domains of amplitude-mediated chimeras.
Even if the boundaries of an incoherent domain remain fixed, the number of deep amplitude minima within it can change.

Localized amplitude depressions accompanied by rapid phase variations also occur in the one-dimensional CGLE during spatiotemporal intermittency \cite{Chate1994}.
Their interaction with the surrounding phase field can sustain disorder \cite{HowardVanHecke2003}, while sources and sinks can connect extended wave domains even in the absence of linear dispersion \cite{SherrattSmithRademacher2010}.
Over a limited time window, intermittent patterns can resemble chimeras.
In one example of CGLE intermittency examined by Kemeth et al.~\cite{KemethEtAl2016}, the coherent fraction occasionally fell to zero, interrupting the coexistence of coherent and incoherent regions.

Localized structures can emerge through a linear instability of an extended wave.
In an optical CGLE with nonlinear terms involving first derivatives, Carvalho et al.~\cite{CarvalhoEtAl2025} traced the formation of stationary and oscillatory dissipative solitons to a modulational instability of continuous waves.
Here we study defects in a regime where the uniform oscillation remains linearly stable, starting from finite-amplitude random initial conditions.
Our central question is whether a stronger dependence of the local frequency on amplitude necessarily increases the mean defect density.

To examine how the answer depends on spatial coupling, we vary the order of the dissipative operator.
Fractional CGLEs arise, for example, near oscillatory instabilities in reaction--superdiffusion systems \cite{NecEtAl2008}.
In two-dimensional simulations of defect turbulence, Torabi and Rezaei \cite{TorabiRezaei2016} reported that lowering the spatial order below two could reduce the defect density at fixed linear and nonlinear dispersion coefficients.
We consider a one-dimensional medium with zero linear dispersion and spatial order $\sigma\geq 2$.
At each fixed $\sigma$, we vary the nonlinear frequency shift $b$ in the equation
\begin{equation}
    \partial_t\psi
    = -(-\partial_x^2)^{\sigma/2}\psi
      + \left\{1-(1+ib)|\psi|^2\right\}\psi,
    \label{eq:cgl}
\end{equation}
where $\psi(x,t)$ is a complex field and the spatial operator has Fourier multiplier $-|k|^\sigma$.
The cases $\sigma=2$ and $\sigma=4$ correspond to ordinary diffusion and biharmonic dissipation, respectively.
In our dimensionless units, increasing $\sigma$ slows the damping of modes with $0<|k|<1$ and accelerates that of modes with $|k|>1$.

For $\psi=R e^{i\theta}$ with $R>0$, the local reaction term contributes $-bR^2$ to $\partial_t\theta$.
For a given intensity dip, the difference $b(1-R^2)$ between this contribution and the rotation rate of the uniform oscillation grows with $b$.
The depth and persistence of the dip, however, depend on the evolution of the surrounding field.
The uniform oscillation $\psi=e^{-ibt}$ remains linearly stable to perturbations of every nonzero wave number throughout the scan.

We count a defect when low local intensity coincides with a large phase difference between neighboring grid points.
We measure the long-time mean number of such defects per unit length and examine the surrounding field in spatiotemporal maps of the intensity.
These maps show how far regions of weak intensity modulation extend and how long they persist.
Identifying a chimera transition would require separate evidence of coexisting coherent and incoherent phase dynamics.

The smallest sampled $b$ for which we detect defects generally increases with $\sigma$.
At $\sigma=2$, the mean density then increases over most of the sampled range of $b$.
Near and above $\sigma=4$, the density rises in two stages.
At $\sigma=4.8$, the mean defect density decreases as $b$ increases between the two rises.
Extended domains of weakly modulated intensity persist over this interval and largely disappear during the second rise.

To test whether the two stages can be explained by static interactions, we examine constrained kink--antikink energies in the real sector at $b=0$.
Biharmonic coupling can produce oscillatory kink tails and alternating attractive and repulsive forces \cite{DeckerEtAl2020}.
Fractional $\phi^4$ models allow kink profiles and bound states to be followed as the spatial order varies between two and four \cite{DeckerEtAl2025}.
We find a repulsive interval already at $\sigma=2.1$, where the second rise is indistinct.
We also study a model with quartic gradient energy whose stationary real kinks reach their asymptotic values at a finite distance from the center.
In this model, both rises are visible despite the absence of static repulsion.
Static repulsion alone therefore cannot account for the two-stage response.

Section~\ref{sec:model} describes the model, numerical methods, and defect criterion.
Section~\ref{sec:dynamics} presents the density survey and spatiotemporal patterns.
Sections~\ref{sec:kinks} and~\ref{sec:compacton} examine the stationary kink interactions and the nonlinear-gradient model, respectively.
We conclude in Section~\ref{sec:conclusions}.

\section{Model and numerical methods}
\label{sec:model}

\subsection{Model and spatial operator}

We consider Eq.~\eqref{eq:cgl} on a one-dimensional periodic domain $x\in[0,L)$.
The field $\psi(x,t)$ is complex, and all quantities are
dimensionless. The coefficients of linear growth, real nonlinear
saturation, and spatial coupling are set to unity. The parameter $b$
controls the amplitude-dependent phase rotation, while $\sigma$
specifies the spatial operator. We write
\begin{equation}
    \mathcal{D}_{\sigma}=-(-\partial_x^2)^{\sigma/2},
    \qquad
    \mathcal{F}_m(\mathcal{D}_{\sigma}\psi)
    =-|k_m|^{\sigma} \mathcal{F}_m(\psi),
    \qquad
    k_m=\frac{2\pi m}{L},
    \label{eq:spatial_operator}
\end{equation}
where $\mathcal{F}_m$ is the Fourier transformation with the wave number $k_m$ for an integer $m$.
This definition fixes the sign of the dissipative
operator for both integer and noninteger $\sigma$.
In particular, $\mathcal{D}_{2}=\partial_x^2$ and $\mathcal{D}_{4}=-\partial_x^4$.
For noninteger $\sigma$, the operator is nonlocal.

For every $b$, the model admits the spatially uniform oscillation $\psi(t)=e^{-ibt}$.
Its linear stability follows by writing $\psi=e^{-ibt}(1+u+iv)$, where $u$ and $v$ are small real perturbations.
To linear order,
\begin{equation}
    \partial_t u=\mathcal{D}_{\sigma}u-2u,
    \qquad
    \partial_t v=\mathcal{D}_{\sigma}v-2bu.
    \label{eq:uniform_linearization}
\end{equation}
The two growth rates for a Fourier mode of wave number $k$ are therefore
\begin{equation}
    \lambda_1(k)=-2-|k|^{\sigma},
    \qquad
    \lambda_2(k)=-|k|^{\sigma}.
    \label{eq:uniform_growth_rates}
\end{equation}
All nonzero-wave-number modes decay, and the $k=0$ phase mode is neutral.
The simulations below probe the nonlinear evolution from random initial conditions in this linearly stable parameter setting.

At $b=0$, the real subspace is invariant, and stationary real fields satisfy $\mathcal{D}_{\sigma}\phi+(1-\phi^2)\phi=0$.
The construction of stationary kink profiles and constrained
kink-antikink configurations is described separately in
Sec.~\ref{sec:kinks}.

\subsection{Spatial discretization and time integration}

The periodic domain is discretized at $N_x$ equally spaced points, $x_j=j\Delta x$, with $\Delta x=L/N_x$ and $j=0,\ldots,N_x-1$.
The main simulations use
\begin{equation}
    \Delta x=\frac18,\qquad
    N_x=65536,\qquad
    L=8192.
    \label{eq:main_resolution}
\end{equation}
Spatial coupling is evaluated using a Fourier representation with the multiplier $-|k_m|^{\sigma}$, where the retained mode indices are $m=-N_x/2,\ldots,N_x/2-1$.
The local nonlinear term is evaluated in physical space.

Time evolution is computed using second-order Strang splitting between the spatial and local parts of the equation \cite{Strang1968}.
We denote these parts by
\begin{equation}
    \partial_t\psi=\mathcal{D}_{\sigma}\psi,
    \qquad
    \partial_t\psi=\mathcal{R}_b(\psi)=\left\{1-(1+ib)|\psi|^2\right\}\psi.
    \label{eq:split_subproblems}
\end{equation}
The spatial subproblem is diagonal in Fourier space, with exact subflow
\begin{equation}
    \mathcal{F}_m(\Phi_{\mathcal D}^{\tau}(\psi))
    =e^{-\tau|k_m|^{\sigma}}\mathcal{F}_m(\psi).
    \label{eq:linear_subflow}
\end{equation}
The reaction subproblem evolves independently at each spatial point.
The exact local subflow becomes
\begin{equation}
    \Phi_{\mathcal R}^{\tau}(\psi)
    =e^\tau \psi \left\{1+|\psi|^2\left(e^{2\tau}-1\right)\right\} ^{-(1+ib)/2},
    \label{eq:reaction_subflow}
\end{equation}
which is applied pointwise in physical space.
For the nonnegative substep durations used here, $Q_\tau(z)>0$.

A full time step is
\begin{equation}
    \psi^{n+1}
    =\Phi_{\mathcal D}^{\Delta t/2}\left(
      \Phi_{\mathcal R}^{\Delta t}\left(
      \Phi_{\mathcal D}^{\Delta t/2}\left(\psi^n\right)
      \right)\right),
    \label{eq:strang_step}
\end{equation}
where $\psi^n$ denotes the discretized field at $t_n=n\Delta t$.
Both subproblems are integrated exactly within each splitting stage,
and the symmetric composition is second-order accurate in time.
The time step is chosen according to the spatial order as
\begin{equation}
    \Delta t=
    \begin{cases}
        1/64,   & \sigma<4,\\
        1/8192, & \sigma\geq4.
    \end{cases}
    \label{eq:time_step}
\end{equation}

The local nonlinear substep is evaluated pointwise in physical space
without explicit dealiasing.

\subsection{Initial conditions and sampling protocol}

The initial field is sampled independently at each grid point from a circularly symmetric complex Gaussian distribution.
Equivalently,
\begin{equation}
    \psi_j(0)=\frac{\xi_j+i\eta_j}{\sqrt{2}},
    \qquad
    \xi_j, \eta_j\sim\mathcal{N}(0,1),
    \label{eq:random_initial_condition}
\end{equation}
where all real random variables $\xi_j$ and $\eta_j$ are mutually independent.
Thus the real and imaginary parts of $\psi_j(0)$ each have zero mean and variance $1/2$, and the expected initial intensity is unity.
This prescription gives spatially uncorrelated initial data on the numerical grid.

For each parameter pair $(b,\sigma)$, the field is evolved through an initial relaxation interval of duration $T_{\mathrm{rel}}=10^3$.
The time origin is then reset for the observation stage.
We denote the observation time by $\tau=t-T_{\mathrm{rel}}$, so that $\tau=0$ marks the end of the relaxation interval.
We treat the subsequent evolution as statistically stationary and record the defect count at unit time intervals over an additional duration $T_{\mathrm{obs}}=10^4$.
The observation duration, sampling interval, and number of recorded samples are
\begin{equation}
    T_{\mathrm{obs}}=10^4,
    \qquad
    \Delta t_{\mathrm{sample}}=1,
    \qquad
    M=10^4.
    \label{eq:sampling_times}
\end{equation}
These relaxation and sampling times are the same for all parameter pairs.
A single random realization is used for each parameter pair, and the reported mean defect density is obtained by averaging the spatially normalized count over the recorded times along that trajectory.

The range of $b$ varies with $\sigma$ to cover the changes in the observed dynamics.
The sampled parameter values are specified with the density survey in Sec.~\ref{sec:dynamics}.
Representative spatiotemporal maps display the intensity $|\psi(x,t)|^2$ over restricted spatial windows and time intervals after relaxation.
Their time origins are reset for presentation.
These displayed intervals are shorter than the intervals used to compute the mean defect densities.

\subsection{Defect detection and density}

We identify localized low-amplitude structures accompanied by a large
phase difference between neighboring grid points. Let
$\psi_j(t)=\psi(x_j,t)$ and define
\begin{equation}
    I_j(t)=|\psi_j(t)|^2,
    \qquad
    \delta\theta_j(t)
    =\operatorname{Arg}\!\left[\psi_j^*(t)\psi_{j+1}(t)\right],
    \label{eq:local_defect_variables}
\end{equation}
where $\operatorname{Arg}$ denotes the principal phase difference
and periodic indexing is used, $\psi_{N_x}=\psi_0$.
The detection indicator is
\begin{equation}
    d_j(t)
    =\mathbf{1}_{\{I_j(t)<\rho_c\}}\,
     \mathbf{1}_{\{|\delta\theta_j(t)|>\theta_c\}},
    \qquad
    \rho_c=0.2,\quad
    \theta_c=\frac{3\pi}{4},
    \label{eq:defect_indicator}
\end{equation}
where $\mathbf{1}_{A}$ equals one when condition $A$ is satisfied
and zero otherwise. The amplitude condition is applied to grid
point $j$, and the phase condition to the link joining $j$ and $j+1$.

The instantaneous number of detections and the defect density per
unit length are
\begin{equation}
    N_{\mathrm d}(t)=\sum_{j=0}^{N_x-1}d_j(t),
    \qquad
    \rho(t)=\frac{N_{\mathrm d}(t)}{L}.
    \label{eq:instantaneous_density}
\end{equation}
The long-time average reported in the density survey is
\begin{equation}
    \overline{\rho}(b,\sigma)
    =\frac{1}{L T_{\mathrm{obs}}}
      \int_{T_{\mathrm{rel}}}^{T_{\mathrm{rel}}+T_{\mathrm{obs}}}
      N_{\mathrm d}(t)\,dt.
    \label{eq:mean_defect_density}
\end{equation}
For $M$ uniformly spaced recorded times $t_n$ in the observation
interval, the corresponding estimator is
\begin{equation}
    \overline{\rho}(b,\sigma)
    \simeq
    \frac{1}{M L}
    \sum_{n=1}^{M}\sum_{j=0}^{N_x-1}d_j(t_n).
    \label{eq:sampled_defect_density}
\end{equation}
Thus the spatial normalization is by the physical domain length
$L$. This observable measures the population of structures satisfying
the specified amplitude and phase criteria. It is an operational
defect count and does not directly measure the rate of phase-slip
events or a topological charge. The density statistics and
spatiotemporal patterns are examined together to characterize the
collective dynamics in Sec.~\ref{sec:dynamics}.

\section{Defect-density response and spatiotemporal dynamics}
\label{sec:dynamics}

We characterize the nonlinear dynamics using the mean defect density $\overline{\rho}(b,\sigma)$ and representative spatiotemporal maps of the intensity $|\psi(x,t)|^2$.
The density measures the population of structures satisfying the amplitude and phase criteria in Eq.~\eqref{eq:defect_indicator}, whereas the intensity maps reveal their spatial setting and the organization of the surrounding field.
We first present the density survey and then compare representative patterns at $\sigma=2.0$, $4.0$, and $4.8$.

\subsection{Overview of the defect-density response}

\begin{figure*}[t]
    \centering
    \includegraphics[width=\linewidth]{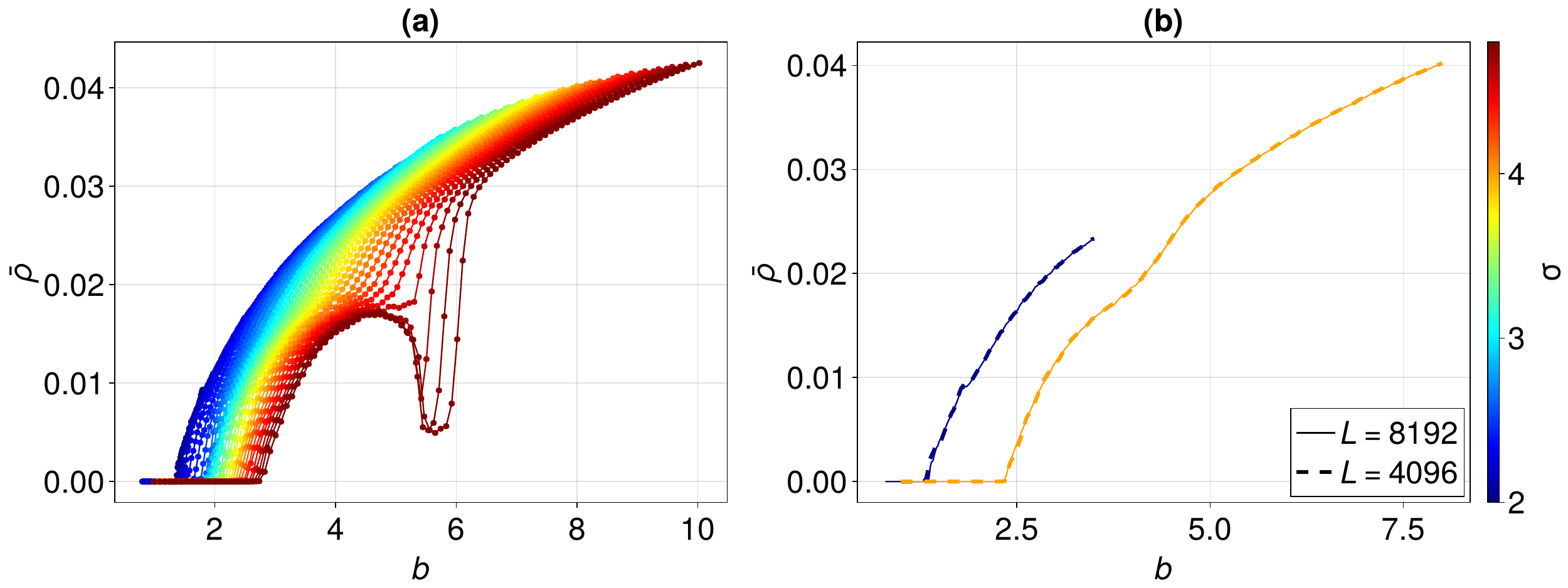}
    \caption{
    Mean defect density $\overline{\rho}$ as a function of the nonlinear frequency-shift parameter $b$ for different spatial orders $\sigma$.
    (a) Density curves for $L=8192$, with color indicating $\sigma$.
    Symbols show computed means and connecting lines are guides to the eye.
    (b) Comparison of $L=8192$ (solid lines) and $L=4096$ (dashed lines) at $\sigma=2$ and $4$, using the same color scale as in panel (a).
    Each mean is defined by Eq.~\eqref{eq:sampled_defect_density} using $10^4$ recorded counts from a single trajectory after the relaxation interval, with the count normalized by the corresponding domain length.
    }
    \label{fig:density_survey}
\end{figure*}

Figure~\ref{fig:density_survey}(a) shows the dependence of $\overline{\rho}$ on $b$ for the sampled spatial orders at $L=8192$.
Each point is the temporal average of the spatially normalized count along one trajectory, following the protocol in Sec.~\ref{sec:model}.
The sampled interval of $b$ varies with $\sigma$ to cover the changes in the observed dynamics.
At sufficiently small $b$, the measured density is zero.
As $b$ increases, a nonzero density is observed, with its first appearance generally shifting toward larger $b$ as $\sigma$ increases.
Here, zero density means that no detections were recorded during the observation interval under the specified criterion.

For spatial orders close to $\sigma=2$, the nonzero-density branch increases predominantly with $b$.
As the spatial order increases, the response develops additional structure beyond this initial increase.
Near and above the biharmonic regime $\sigma \simeq 4$, a further increase becomes distinguishable at larger $b$.
At the highest spatial orders shown, this is preceded by a pronounced decrease of the density over an intermediate interval.
Thus increasing the nonlinear frequency-shift parameter can reduce the measured defect population before the density rises again.
We refer to the separation between the initial appearance of a nonzero density and the subsequent pronounced increase as a \textit{two-stage density response}.

Figure~\ref{fig:density_survey}(b) compares the density curves for $L=8192$ and $L=4096$ at $\sigma=2$ and $4$.
The smaller-system simulations use the same grid spacing, $\Delta x=1/8$, and the same relaxation and sampling protocol.
The curves closely overlap on the scale of the plot across the sampled intervals of $b$.
Both the predominantly increasing response at $\sigma=2$ and the two-stage response at $\sigma=4$ are reproduced in the smaller system.
The comparison therefore indicates that halving the domain length has little effect on the mean defect density at these two representative spatial orders.

\subsection{Spatiotemporal patterns at second-order coupling}

\begin{figure*}[t]
    \includegraphics[width = \linewidth]{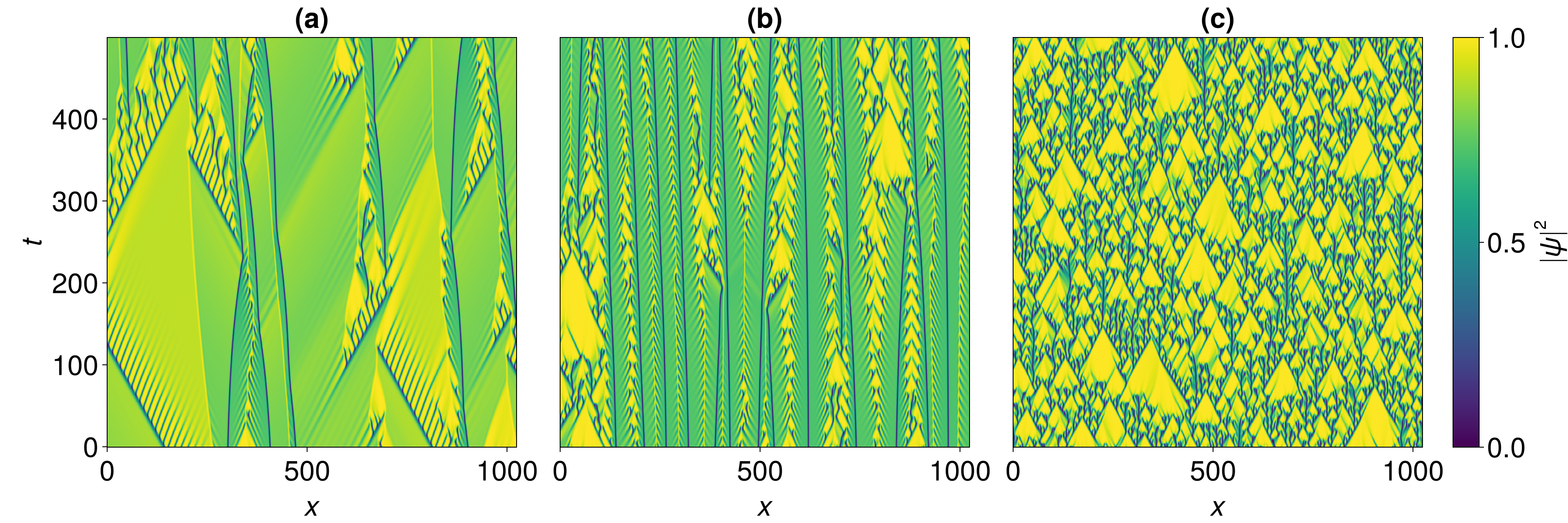}
    \caption{
    Representative spatiotemporal intensity maps at $\sigma=2.0$ for (a) $b=1.38$, (b) $b=1.60$, and (c) $b=2.0$.
    Color represents $|\psi(x,t)|^2$.
    All panels display restricted spatial and temporal windows after relaxation; the displayed time origins are shifted for presentation.
    The density averages use the longer observation interval specified in Sec.~\ref{sec:model}.
    }
    \label{fig:patterns_sigma21}
\end{figure*}

Figure~\ref{fig:patterns_sigma21} shows representative intensity maps at $\sigma=2.0$ for $b=1.38$, $1.60$, and $2.0$.
At $b=1.38$, narrow, nearly vertical intensity tracks persist over substantial portions of the displayed time window within an extended, comparatively smooth background whose intensity is below unity.
Localized regions with oblique modulations are also visible.

At $b=1.60$, persistent tracks and elongated bands coexist with repeated oblique modulations in the surrounding field.
The arrangement retains a pronounced temporal persistence even as the internal intensity pattern becomes more structured.
At $b=2.0$, irregular intersecting tracks and finer intensity variations extend across most of the window, with smaller smooth regions remaining between them.
These examples show changes in both the persistence of localized intensity structures and the spatial organization of the surrounding field as $b$ increases.
Additional simulations at $\sigma=2.1$ exhibit qualitatively similar spatiotemporal patterns (not shown).

The displayed maps are restricted windows of the evolution after relaxation, rather than the full space and time domains used for the density average.
Moreover, an intensity depression contributes to the measured defect count only when it also satisfies the phase-difference condition in Eq.~\eqref{eq:defect_indicator}.
The maps therefore complement the density measurement by showing the organization of the field, without identifying every dark feature with a counted defect.

\subsection{Intermediate organization near and above the biharmonic regime}

\begin{figure*}[t]
    \includegraphics[width = \linewidth]{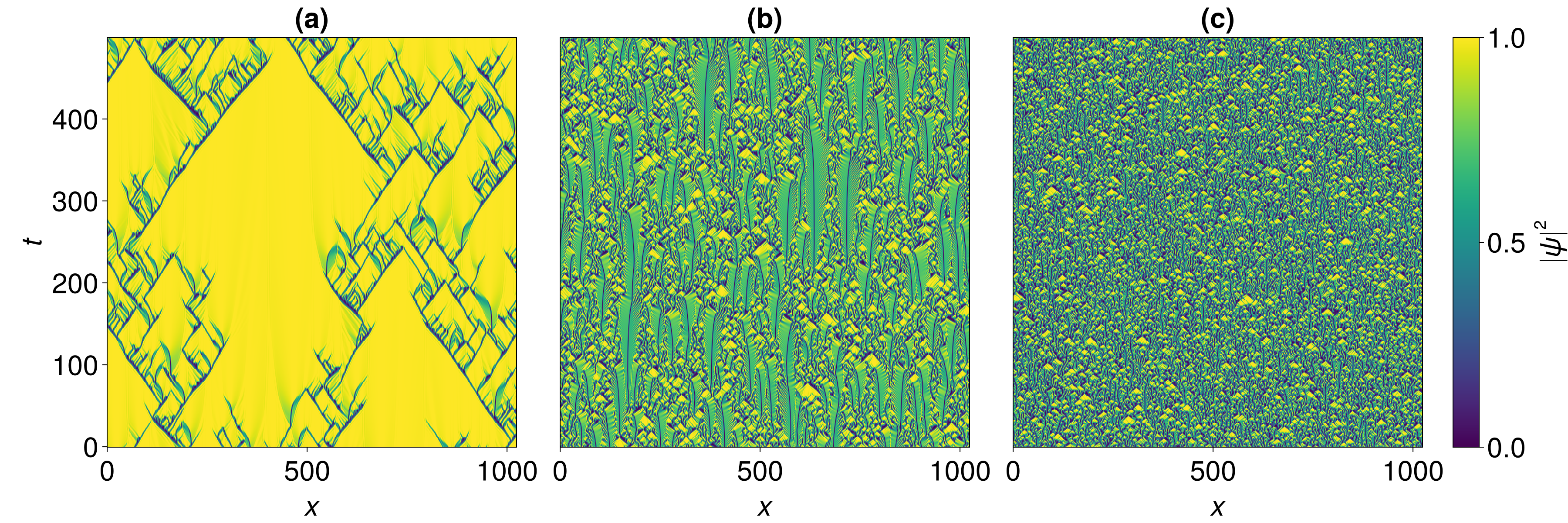}
    \caption{
    Representative dynamics at the biharmonic order $\sigma=4.0$ for (a) $b=2.5$, (b) $b=4.2$, and (c) $b=5.55$.
    Each panel shows a spatiotemporal map of $|\psi(x,t)|^2$.
    The sequence illustrates broad near-unit-intensity regions at lower $b$, elongated internally modulated domains at intermediate $b$, and widespread fine irregular structure at larger $b$.
    All examples are drawn from the evolution after relaxation and cover restricted windows of the full simulation.
    The maps display intensity, rather than the binary defect indicator.
    }
    \label{fig:patterns_sigma40}
\end{figure*}

The higher-order examples reveal additional changes in the organization of the intensity field.
At $\sigma=4.0$, shown in Fig.~\ref{fig:patterns_sigma40}, the pattern at $b=2.5$ consists of broad regions with intensity close to unity separated by inclined and curved low-intensity tracks.
At $b=4.2$, elongated domains with reduced intensity and fine internal modulation are conspicuous within a more densely structured background.
At $b=5.55$, fine irregular variations occupy most of the displayed window, and the large smooth regions are less prominent.
These images provide context for the change in the density response, although they do not identify an abrupt boundary between two patterns.

\begin{figure*}[t]
    \centering
    \includegraphics[width = 0.75\linewidth]{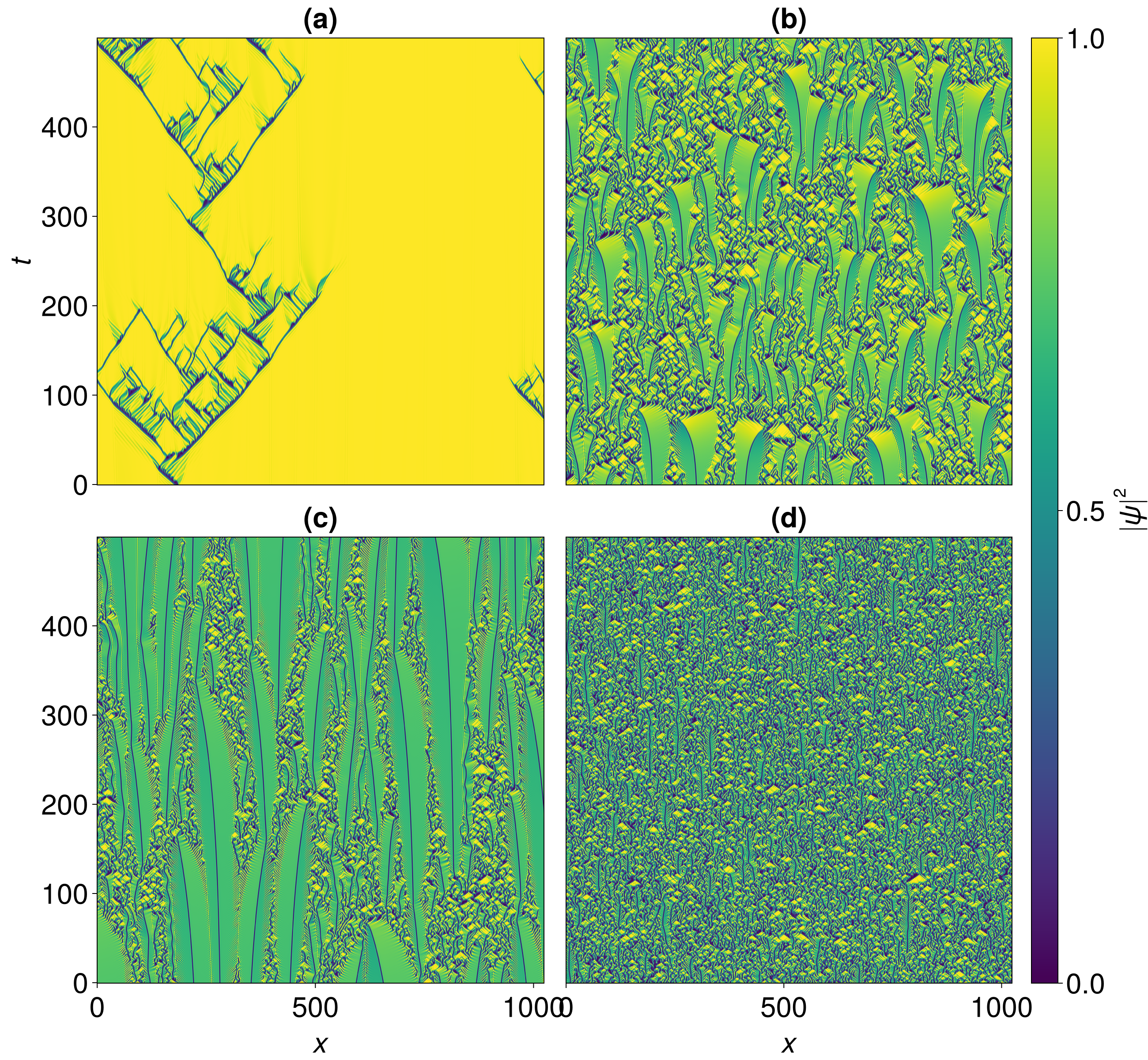}
    \caption{
    Representative dynamics above the biharmonic order, at $\sigma=4.8$, for (a) $b=2.78$, (b) $b=4.65$,
    (c) $b=5.33$, and (d) $b=6.46$.
    Each panel shows a spatiotemporal map of $|\psi(x,t)|^2$.
    Extended regions of comparatively smooth, reduced intensity coexist with narrow tracks and irregular
    patches in the intermediate examples.
    At $b=6.46$, fine irregular structure occupies most of the displayed window.
    These selected examples illustrate changes in organization across the density response and do not
    locate a phase boundary.
    As in Fig.~\ref{fig:patterns_sigma40}, the panels show restricted windows after relaxation.
    }
    \label{fig:patterns_sigma48}
\end{figure*}

The intermediate organization is particularly apparent in the $\sigma=4.8$ examples in Fig.~\ref{fig:patterns_sigma48}.
At $b=2.78$, relatively sparse inclined tracks separate broad regions with intensity close to unity.
At $b=4.65$, extended domains of comparatively smooth, reduced intensity coexist with narrow tracks and irregularly structured patches.
In the example at $b=5.33$, some of these smooth domains and their associated narrow tracks remain visible over substantial parts of the displayed time window.

At $b=6.46$, fine irregular structures occupy almost the entire displayed window, while the extensive smooth domains seen at intermediate $b$ are largely absent.
The density survey and these representative patterns thus reveal two aspects of the intermediate regime: a reduction in the measured defect population and a spatial organization in which extended smooth regions coexist with strongly structured patches.
The subsequent rise in density is accompanied by more widespread irregular intensity variations at larger $b$.

The distinction concerns the arrangement of the surrounding field as well as the number of localized detections.
A nonzero density can coexist with structures that remain at similar positions over a displayed interval, so the density alone does not measure their mobility or the rate of creation and annihilation events.
Conversely, broad domains of reduced intensity need not satisfy the local defect criterion.
These observations motivate using the density curves and spatiotemporal maps together when comparing the different parameter regimes.

\subsection{Implications for the collective dynamics}

The main result of the survey is that changing the spatial order modifies both the onset of a nonzero measured density and its subsequent dependence on $b$.
Near and above the biharmonic regime, the first appearance of defects is separated from a further pronounced rise in their density.
At the highest spatial orders sampled, an intervening density suppression coincides, in the examples shown, with extended smooth domains interspersed with localized intensity structures.
Persistent intensity tracks occur in both the second-order and higher-order examples.
The comparison therefore concerns how their organization and the extent of smooth domains vary along the respective density curves.

These changes occur while the spatially uniform oscillation remains linearly stable, as shown by Eq.~\eqref{eq:uniform_growth_rates}.
The observed density response therefore characterizes nonlinear evolution from the specified finite-amplitude random initial conditions.
The simultaneous changes in localized structures and extended domains also motivate treating the surrounding field as part of the dynamical description.
Related studies of the CGLE have demonstrated the importance of an evolving background phase field for hole--defect dynamics \cite{HowardVanHecke2003}.

The present results establish a two-stage response within the stated simulation and sampling protocol.
Determining whether the changes define distinct phase transitions would require characterizing their dependence on system size, observation time, and initial realization.
We therefore use the density response and pattern organization to distinguish the observed regimes without assigning critical exponents or a universality class.

To examine structural features associated with the spatial coupling, we next consider stationary real-field kinks and constrained kink--antikink pair energies.
These calculations provide information about localized profiles and their interactions, while the nonequilibrium evolution studied here also includes amplitude-dependent phase rotation and an evolving complex background.

\section{Stationary kinks and constrained pair interactions}
\label{sec:kinks}

The second rise in defect density becomes prominent near and above $\sigma=4$ (Sec.~\ref{sec:dynamics}).
To see whether the interaction between two stationary interfaces changes over the same range of $\sigma$, we first examine the real subspace at $b=0$.
Figures~\ref{fig:stationary_kink_profiles}(a) and~\ref{fig:constrained_pair_energy}(a) also show, as black dashed curves, the compact kink and the pair energy of the nonlinear-gradient model introduced in Sec.~\ref{sec:compacton}.

\subsection{Stationary problem and iteration}
\label{subsec:static_newton}

A stationary real field $\phi$ satisfies
\begin{equation}
    \mathcal D_\sigma\phi+(1-\phi^2)\phi=0,
    \label{eq:stationary_real_kink}
\end{equation}
where $\mathcal D_\sigma$ has Fourier multiplier $-|k|^\sigma$.
An isolated increasing kink centered at the origin obeys
\begin{equation}
    \phi(-\infty)=-1,\qquad \phi(0)=0,\qquad \phi(+\infty)=1.
    \label{eq:kink_boundary_conditions}
\end{equation}
On a periodic cell of length $L_{\mathrm{cell}}$, the corresponding real-field energy is
\begin{equation}
    E_\sigma[\phi]=\int_0^{L_{\mathrm{cell}}}\!dx\,
    \left[\frac12\left|(-\partial_x^2)^{\sigma/4}\phi\right|^2
          +\frac14(\phi^2-1)^2\right].
    \label{eq:real_field_energy}
\end{equation}
The gradient term reduces to $\phi_x^2/2$ at $\sigma=2$ and to
$\phi_{xx}^2/2$ at $\sigma=4$.

We use a periodic grid with $N$ sites and spacing $\Delta x=1/8$.
With $m=-N/2,\ldots,N/2-1$, we define
\begin{equation}
    \mathcal F_m(\phi)=\frac{1}{N}\sum_{j=0}^{N-1}
    \phi_j e^{-2\pi i m j/N},\qquad k_m=\frac{2\pi m}{L_{\mathrm{cell}}}.
    \label{eq:static_discrete_fourier}
\end{equation}
The discrete energy is then
\begin{equation}
    E_{\sigma,h}[\phi]=\frac{L_{\mathrm{cell}}}{2}
    \sum_m |k_m|^\sigma |\mathcal F_m(\phi)|^2
    +\frac{\Delta x}{4}\sum_{j=0}^{N-1}(\phi_j^2-1)^2.
    \label{eq:static_discrete_energy}
\end{equation}

We solve the discrete stationary equations by Newton's method for both the individual kink profiles and the constrained pairs.

To approximate a single kink on the periodic grid, we place a kink and an antikink half a period apart, fix both centers at zero, and hold the field at $+1$ and $-1$ midway along the two intervening intervals.
We translate the increasing transition to $x=0$ and plot its positive-$x$ side.
The finite cell and the imposed values limit the distances over which this construction approximates an isolated kink.

\subsection{Kink profiles and crossings of the homogeneous state}
\label{subsec:kink_profiles}

\begin{figure*}[tbp]
    \centering
    \includegraphics[width=\linewidth]{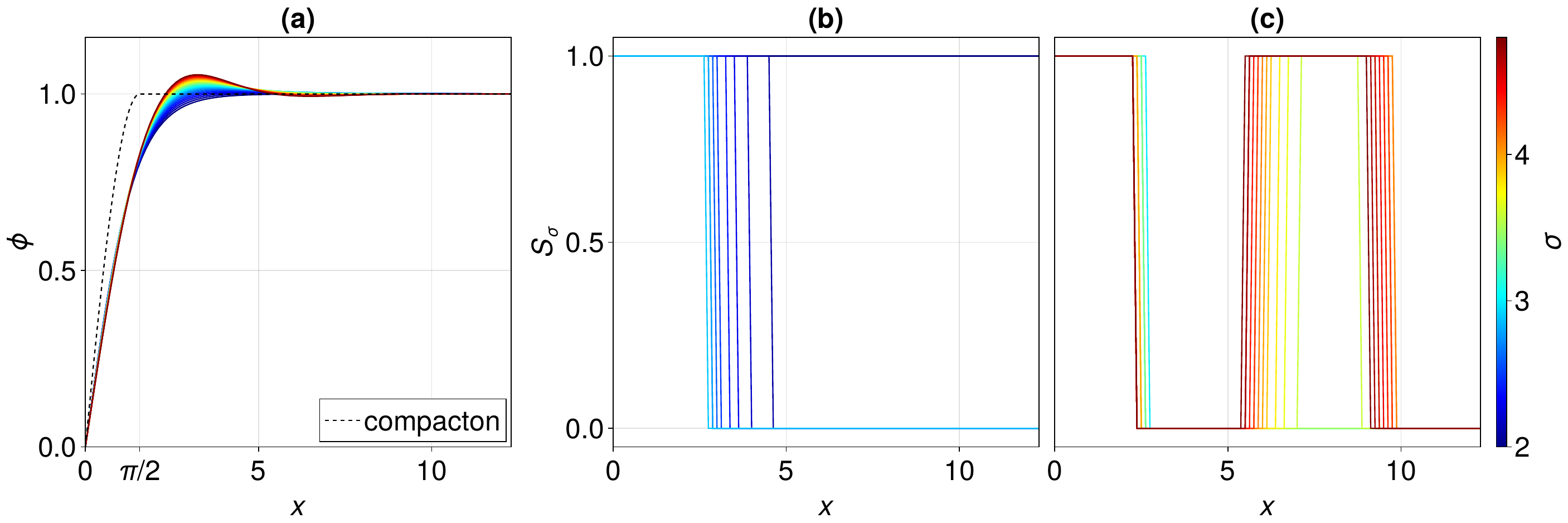}
    \caption{Stationary real kinks at $b=0$.
    (a) The colored curves show the increasing transition for $\sigma=2.0,2.1,\ldots,4.8$.
    The black dashed curve is the exact compact kink of Eq.~\eqref{eq:compact_kink} with $x_0=0$.
    (b,c) The indicator $S_\sigma$ for (b) $\sigma=2.0,2.1,\ldots,2.9$ and (c) $\sigma=3.0,3.1,\ldots,4.8$.
    A value of one denotes $\phi_\sigma<1$ and zero denotes $\phi_\sigma\geq1$.
    All panels use the same color scale.}
    \label{fig:stationary_kink_profiles}
\end{figure*}

At $\sigma=2$ the infinite-line solution and its large-$x$ behavior are
\begin{equation}
    \phi_2(x)=\tanh(x/\sqrt{2}),\qquad
    1-\phi_2(x)\sim 2e^{-\sqrt{2}x}.
    \label{eq:second_order_kink}
\end{equation}
Its energy is $E_{\mathrm K,2}=2\sqrt{2}/3$ in the normalization of Eq.~\eqref{eq:real_field_energy}.
The profile increases monotonically toward unity.
At the next sampled order, $\sigma=2.1$, the profile already overshoots unity.
The overshoot grows as $\sigma$ increases [Fig.~\ref{fig:stationary_kink_profiles}(a)].

To resolve small excursions in the tail, we plot
\begin{equation}
    S_\sigma(x)=\mathbf{1}_{\{1-\phi_\sigma(x)>0\}},
    \qquad x>0.
    \label{eq:kink_tail_indicator}
\end{equation}
At $\sigma=2$, $S_\sigma$ remains equal to one throughout the displayed interval.
For $\sigma=2.1$ through $3.5$, we resolve one switch from one to zero Figs.~\ref{fig:stationary_kink_profiles}(b,c)].
At $\sigma=3.6$ the profile first returns below unity after the overshoot and then crosses unity again.
The first downward crossing of $\phi_\sigma=1$ moves inward from $x\simeq7.1$ at $\sigma=3.6$ to $x\simeq6.1$ at $\sigma=4.0$ and $x\simeq5.4$ at $\sigma=4.8$.

The indicator records the sign of the deviation from unity regardless of its magnitude.
Its interpretation at large distances depends on the spatial operator.
At $\sigma=4$, linearization about $\phi=1$ with $\eta=\phi-1$ gives
\begin{equation}
    \partial_x^4\eta+2\eta=0.
    \label{eq:biharmonic_tail_linearization}
\end{equation}
The decaying modes yield the leading tail
\begin{equation}
    \phi_4(x)-1=A e^{-a x}\cos(a x+\delta)+o(e^{-a x}),
    \qquad a=2^{-1/4},
    \label{eq:biharmonic_kink_tail}
\end{equation}
with $A$ and $\delta$ fixed by the kink core \cite{DeckerEtAl2020}.
For nonlocal orders, oscillations at intermediate distances can precede an algebraic tail \cite{DeckerEtAl2025}.
In particular, for the odd kinks constructed in Ref.~\cite{StefanovKevrekidis2026} at $2<\sigma<4$,
\begin{equation}
    \phi_\sigma(x)-1=C_\sigma x^{-\sigma}+o(x^{-\sigma}),
    \qquad C_\sigma>0\quad (x\to+\infty).
    \label{eq:fractional_kink_tail}
\end{equation}
These kinks ultimately approach unity from above.
We therefore restrict the crossing counts to the interval shown in Fig.~\ref{fig:stationary_kink_profiles}.

\subsection{Constrained kink--antikink interaction energies}
\label{subsec:kink_pairs}

For the pair calculations we use a periodic cell of length $L_{\mathrm p}=50$ with $N_{\mathrm p}=400$ sites. We choose the origin so that the kink lies at $x_{\mathrm K}=25$ and set
\begin{equation}
    x_{\mathrm A}=25-r,\qquad r=nh,\quad n=1,\ldots,100.
    \label{eq:kink_pair_separation}
\end{equation}
Here $r$ is the full distance between the centers.
For each $r$ we fix only $\phi(x_{\mathrm A})=\phi(x_{\mathrm K})=0$, leaving the other $398$ values free. Starting at $\sigma=2$, we use the solution at the preceding order as the initial guess at the same separation.


We use twice the numerical single-kink energy $E_{\mathrm K,\sigma}$ at the same order and grid spacing as our reference.
The interaction energy and the force conjugate to the separation are
\begin{align}
    \begin{aligned}
        E_{\mathrm{pair},\sigma}(r)
           &=E_{\sigma,h}[\phi_r]-2E_{\mathrm K,\sigma}, \\
        F_\sigma(r)&=-\frac{dE_{\mathrm{pair},\sigma}}{dr}.
    \end{aligned}
    \label{eq:kink_pair_interaction_energy}
\end{align}
A positive energy slope favors decreasing $r$ (attraction), and a negative slope favors increasing $r$ (repulsion).
This interpretation is independent of the additive reference.
We infer the slope from neighboring sampled separations.
The periodic energy includes both intervals between the interfaces.

\begin{figure*}[tbp]
    \centering
    \includegraphics[width=\linewidth]{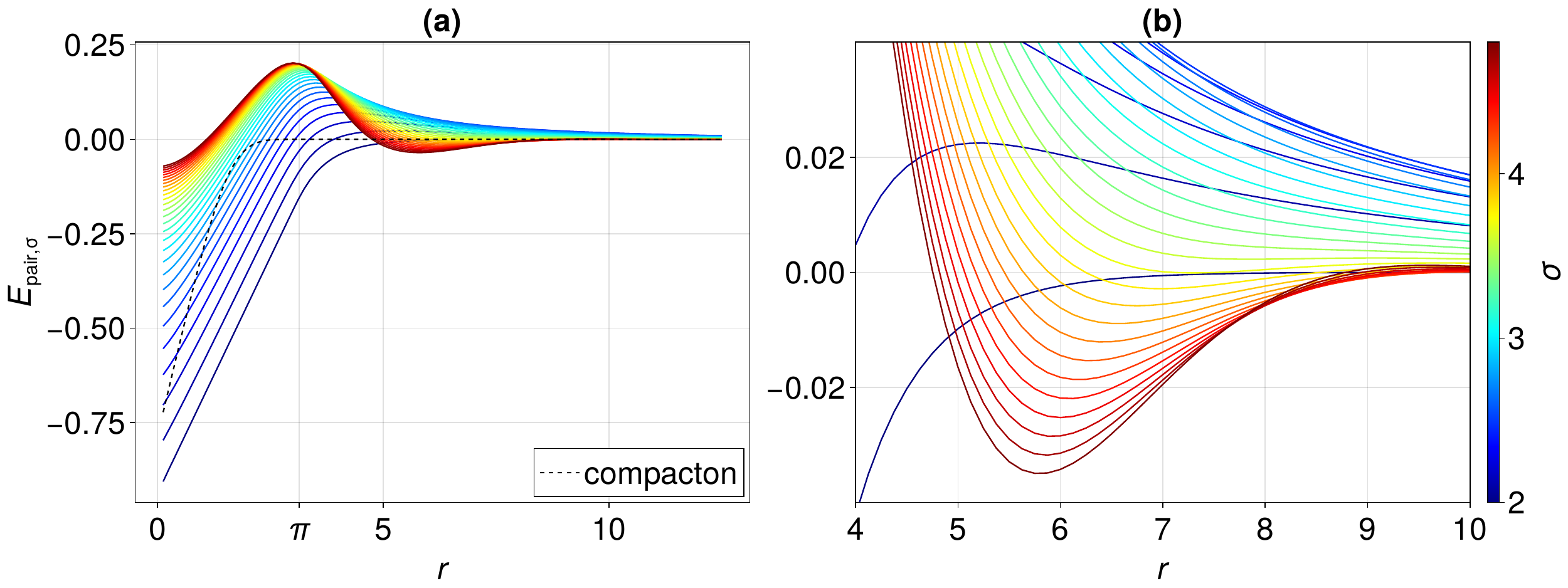}
    \caption{Constrained pair energy versus the full kink--antikink separation $r$ at $b=0$.
    (a) Colored curves show $E_{\mathrm{pair},\sigma}$ for $\sigma=2.0,2.1,\ldots,4.8$.
    The black dashed curve shows $E_{\mathrm{pair},\mathrm c}$ for the nonlinear-gradient model of Sec.~\ref{sec:compacton}.
    The tick at $r=\pi$ marks the separation at which the compact cores cease to overlap in the continuum.
    (b) Enlarged view of the colored curves for $4\leq r\leq10$.
    Positive and negative slopes indicate attraction and repulsion, respectively.
    Each model uses its own energy normalization and reference.}
    \label{fig:constrained_pair_energy}
\end{figure*}

At $\sigma=2$ the energy increases toward its reference value over the resolved interaction region [Fig.~\ref{fig:constrained_pair_energy}(a)].
At $\sigma=2.1$ a shallow maximum is already visible at $r=5.25$.
The maximum moves to $r=3.375$ at $\sigma=3$ and to $r=3.125$ at $\sigma=4$.
On crossing this maximum in the direction of increasing $r$, the interaction changes from attractive to repulsive.

Figure~\ref{fig:constrained_pair_energy}(b) resolves a further change at larger separations.
At $\sigma=3.6$ a shallow minimum appears at $r=7.875$, followed by a local maximum at $r=9.125$.
Although the energy at this minimum is positive, its increase between the two extrema implies attraction over that interval.
As $\sigma$ increases, the minimum deepens and moves inward to $r=6.625$ at $\sigma=4$ and $r=5.75$ at $\sigma=4.8$.
These positions refer to extrema on the sampled grid.

The return of the kink below unity and the first minimum beyond the main energy maximum are thus both resolved at $\sigma=3.6$ in our scan.
Their inward shifts follow similar trends, although $x$ and $r$ measure different distances.
In a continuation of unconstrained stationary pairs in a fractional $\phi^4$ model, Decker et al.~\cite{DeckerEtAl2025} found a saddle--center bifurcation near order $3.57$.
The additional extrema in our constrained energy are consistent with this result.

\subsection{Relation to the nonequilibrium defect dynamics}

A repulsive interval is present as early as $\sigma=2.1$, well before the second rise in the defect density becomes prominent.
The emergence of a second attractive interval at larger orders provides a further distinction between the static profiles.
Its effect on the dynamics depends on how the complex field evolves around a defect.

In fact, inserting $\psi(x,t)=e^{-ibt}\phi(x)$ into Eq.~\eqref{eq:cgl} for a solution of Eq.~\eqref{eq:stationary_real_kink} would require $b\phi(1-\phi^2)=0$ throughout the core.
A nontrivial kink cannot satisfy this condition for $b\ne0$.
Thus the real stationary calculation alone cannot predict the motion of the detected structures.
To test whether a two-stage density response can also occur in the absence of static repulsion, we next consider the compact kinks shown by the dashed curves.

\section{Comparison with a nonlinear-gradient model}
\label{sec:compacton}

The black dashed curves in Figs.~\ref{fig:stationary_kink_profiles}(a) and~\ref{fig:constrained_pair_energy}(a) correspond to a model with quartic gradient energy.
We retain the local frequency shift of Eq.~\eqref{eq:cgl} and change the spatial coupling.
This choice allows us to determine the range and sign of the static interaction analytically and then compare the density response with that of the linear-coupling family.

\subsection{Nonlinear spatial coupling and compact stationary kinks}

For a complex field $f(x,t)$ we take
\begin{equation}
    E_{\mathrm c}[f]=\int dx\,
    \left[\frac16|f_x|^4+\frac12(|f|^2-1)^2\right].
    \label{eq:compacton_energy}
\end{equation}
Quartic gradient energies can support compact kinks even for smooth potentials \cite{AdamEtAl2007}.
Treating $f$ and $f^*$ as independent variables in the functional derivative gives the evolution equation
\begin{equation}
    \partial_t f
      =-\frac{\delta E_{\mathrm c}}{\delta f^*}-ib|f|^2 f
      =\frac13\partial_x\!\left(|f_x|^2f_x\right)
        +\left[1-(1+ib)|f|^2\right]f.
    \label{eq:compacton_cgl}
\end{equation}
For smooth fields the spatial term satisfies
\begin{equation}
    \frac13\partial_x\!\left(|f_x|^2f_x\right)
     =\frac13\left(2|f_x|^2 f_{xx}+f_x^2 f_{xx}^*\right).
    \label{eq:compacton_spatial_term}
\end{equation}
The coefficients of the second derivatives vanish wherever $f_x=0$.

At $b=0$ the real stationary equation is
\begin{equation}
    \frac13\partial_x\!\left[(\phi_x)^3\right]
      +(1-\phi^2)\phi=0.
    \label{eq:compacton_stationary}
\end{equation}
For a kink joining the two homogeneous states with vanishing gradient, its first integral reads
\begin{equation}
    (\phi_x)^4=(1-\phi^2)^2.
    \label{eq:compacton_first_integral}
\end{equation}
On the increasing part of the kink, $d\phi/dx=\sqrt{1-\phi^2}$.
The solution centered at $x_0$ is therefore
\begin{equation}
    \phi_{\mathrm c}(x)=
    \begin{cases}
        -1, & x-x_0\leq-\pi/2,\\
        \sin(x-x_0), & |x-x_0|<\pi/2,\\
        1, & x-x_0\geq\pi/2.
    \end{cases}
    \label{eq:compact_kink}
\end{equation}
Both the gradient and the energy density vanish outside an interval of width $\pi$ [Fig.~\ref{fig:stationary_kink_profiles}(a)].
Within this interval the energy density is $2\cos^4(x-x_0)/3$, giving a single-kink energy $E_{\mathrm K,\mathrm c}=\pi/4$.

\subsection{Constrained interactions between compact kinks}
\label{subsec:compact_pairs}

Consider a kink and an antikink pinned at two zeros a distance $r$ apart.
We take the field to have opposite signs on the two intervals between the zeros.
In the continuum, when both intervals have length at least $\pi$, we can join two copies of the transition in
Eq.~\eqref{eq:compact_kink} with opposite orientations and fill the remaining space with the corresponding homogeneous states.
The energy is then $2E_{\mathrm K,\mathrm c}$, independent of $r$.

For $0<r<\pi$, we consider the symmetric branch with a single maximum of $|\phi|$ at the midpoint of the shorter interval.
We denote this maximum by $a(r)$.
To obtain the force, let $\mathcal L$ be the real energy density in Eq.~\eqref{eq:compacton_energy}.
On each interval the first integral
\begin{equation}
    P=\phi_x\frac{\partial\mathcal L}{\partial\phi_x}-\mathcal L
      =\frac12\left[(\phi_x)^4-(1-\phi^2)^2\right]
    \label{eq:compacton_pressure}
\end{equation}
is constant. At the midpoint $\phi_x=0$, so $P_{\mathrm{in}}=-[1-a(r)^2]^2/2$.
Integrating from a pinned zero to the midpoint gives
\begin{equation}
    \frac{r}{2}=\int_0^{a(r)}
    \frac{du}{\big[(1-u^2)^2-(1-a(r)^2)^2\big]^{1/4}}.
    \label{eq:compacton_pair_quadrature}
\end{equation}
At $a=1$ the integral equals $\pi/2$.
Hence the field cannot reach unit magnitude and return to zero for $r<\pi$, so $a(r)<1$.
The complementary interval is longer than $\pi$ for every separation considered here, giving $P_{\mathrm{out}}=0$.

Let $U(\ell)$ be the stationary energy of an interval of length $\ell$ with both endpoint values fixed at zero.
Varying the right endpoint gives $dU/d\ell=\mathcal L-\phi_x\partial\mathcal L/ \partial\phi_x=-P$.
The energy of the pair is $U(r)+U(L_{\mathrm p}-r)$.
With the sign convention of Eq.~\eqref{eq:kink_pair_interaction_energy}, the continuum force is therefore
\begin{equation}
    F_{\mathrm c}(r)=P_{\mathrm{in}}-P_{\mathrm{out}}
    =\begin{cases}
      -\dfrac12[1-a(r)^2]^2, & 0<r<\pi,\\[2pt]
      0, & \pi\leq r\leq L_{\mathrm p}/2.
    \end{cases}
    \label{eq:compacton_pair_force}
\end{equation}
The force is attractive while the cores overlap.
Both the force and the interaction energy vanish once the cores separate.

For the dashed curve in Fig.~\ref{fig:constrained_pair_energy}(a) we use the grid and separations of Sec.~\ref{subsec:kink_pairs}.
With periodic differences $s_j=(\phi_{j+1}-\phi_j)/\Delta x$, the energy is
\begin{equation}
    E_{\mathrm c,\Delta x}[\phi]=\Delta x \sum_j
    \left[\frac{s_j^4}{6}+\frac{(1-\phi_j^2)^2}{2}\right].
    \label{eq:compacton_discrete_energy}
\end{equation}
The two pinned zeros decouple the intervals.

The sampled maximum for $\sigma=4$ lies at $r=3.125$, close to the compact-kink width.
Just beyond $r=\pi$, the biharmonic pair repels and the compact pair has zero force.
The models use different energy normalizations, so we focus on the signs of the slopes and the positions of the extrema.

\subsection{Defect-density response and representative dynamics}
\label{subsec:compact_dynamics}

We now evolve the complex field using Eq.~\eqref{eq:compacton_cgl}.
For these time-dependent simulations we use the periodic grid of Eq.~\eqref{eq:main_resolution} ($N_x=65536$, $\Delta x=1/8$, $L=8192$), Fourier differentiation, and fourth-order Runge--Kutta time integration.
We evaluate nonlinear products in physical space without explicit dealiasing.

To smooth the initially uncorrelated complex Gaussian field of Eq.~\eqref{eq:random_initial_condition}, we first evolve it at $b=0$ for $T_{\mathrm{prep}}=4$ with $\Delta t_{\mathrm{prep}}=1/16384$.
We then set $b$ to its target value, use $\Delta t=1/256$, and allow a further $T_{\mathrm{rel}}=10^3$ for relaxation.
After resetting the clock, we record the defect count at unit intervals for $T_{\mathrm{obs}}=10^4$.
We apply Eq.~\eqref{eq:defect_indicator} to $f$ with $\rho_c=0.2$ and $\theta_c=3\pi/4$.
The mean density $\overline{\rho}_{\mathrm{nl}}(b)$ is the average of the count divided by $L$ over $10^4$ samples from one trajectory per $b$, as in Eq.~\eqref{eq:sampled_defect_density}.

\begin{figure}[tbp]
    \centering
    \includegraphics[width=0.55\linewidth]{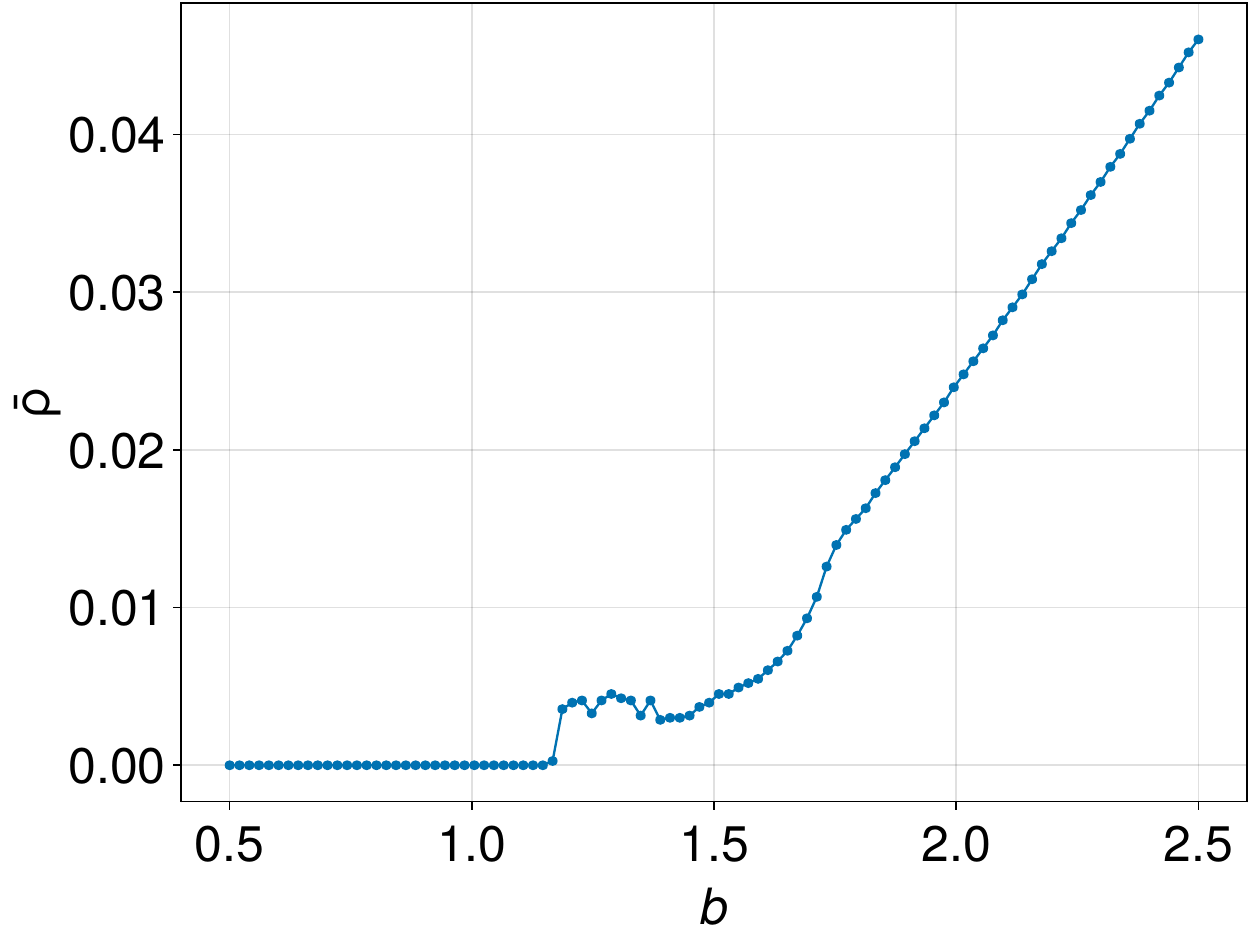}
    \caption{Mean defect density $\overline{\rho}_{\mathrm{nl}}$
    versus $b$ for the nonlinear-gradient model.
    Each point averages the number of detections per unit length over $10^4$ sampling times along one trajectory after relaxation.
    The line guides the eye.
    The initial appearance of defects near $b=1.2$ and the steeper rise near $b=1.7$ are separated by a range of low density.}
    \label{fig:compacton_density}
\end{figure}

The first nonzero density appears near $b=1.2$ (Fig.~\ref{fig:compacton_density}).
The density passes through a shallow maximum and decreases before rising again, more steeply around $b=1.7$.
As in Sec.~\ref{sec:dynamics}, we use these features to describe the two stages without assigning critical points.

\begin{figure*}[tbp]
    \centering
    \includegraphics[width=\linewidth]{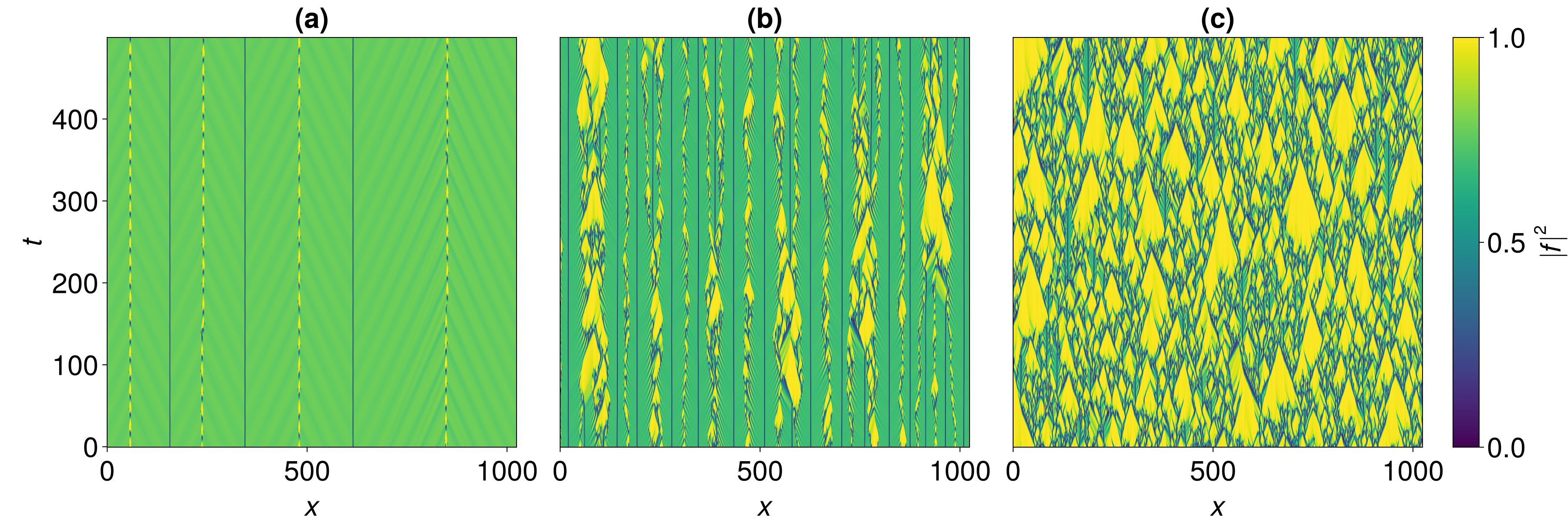}
    \caption{Space--time maps of $|f(x,t)|^2$ in the nonlinear-gradient model at (a) $b=1.28$, (b) $b=1.69$, and (c) $b=1.89$.
    The panels show portions of the domain over short time windows after relaxation, with the time origin shifted for display.
    The color scale is common to all panels. Defect detection also requires the phase difference in Eq.~\eqref{eq:defect_indicator}.}
    \label{fig:compacton_patterns}
\end{figure*}

At $b=1.28$, nearly vertical tracks enclose broad regions of weakly modulated intensity [Fig.~\ref{fig:compacton_patterns}(a)].
At $b=1.69$, irregular patches spread between persistent tracks [Fig.~\ref{fig:compacton_patterns}(b)].
At $b=1.89$, a dense network of inclined structures occupies most of the window
[Fig.~\ref{fig:compacton_patterns}(c)].

\subsection{Relation to the model with linear spatial coupling}
\label{subsec:compact_comparison}

In both the nonlinear-gradient model and the $\sigma=4.8$ example of Sec.~\ref{sec:dynamics}, the density decreases over part of the intermediate range of $b$.
Extended regions of weak intensity modulation persist in this range.
As the density rises again, irregular variations spread across the observation window.
The comparison with Figs.~\ref{fig:stationary_kink_profiles} and~\ref{fig:constrained_pair_energy} places two limits on a static explanation.
A repulsive interval already occurs at $\sigma=2.1$, where the second rise is indistinct.
Conversely, the nonlinear-gradient model exhibits a two-stage response even though its real compact kinks have no repulsive interval.
The sign of the static pair force alone therefore cannot account for the observed density response.

A connection between the two spatial couplings is apparent in a field of unit amplitude.
Setting $f=e^{i\theta(x)}$ gives
\begin{equation}
    |f_x|^4=(\theta_x)^4,\qquad
    |f_{xx}|^2=(\theta_{xx})^2+(\theta_x)^4.
    \label{eq:compacton_phase_gradient_comparison}
\end{equation}
Thus the nonlinear-gradient energy and the $\sigma=4$ energy both contain a term quartic in the phase gradient.
The biharmonic energy also penalizes phase curvature.
The fixed-amplitude restriction breaks down in the low-intensity cores used to detect defects.

The two models also differ in their response to small perturbations of the uniform oscillation.
Substitution of $f=e^{-ibt}(1+u+iv)$ in Eq.~\eqref{eq:compacton_cgl} gives, to linear order,
\begin{equation}
    \partial_t u=-2u,\qquad \partial_t v=-2bu.
    \label{eq:compacton_uniform_linearization}
\end{equation}
The nonlinear gradient term enters at cubic order, so a pure phase perturbation has no linear damping at any wave number.
In the linear-coupling family it decays at rate $|k|^\sigma$ for every $k\ne0$ [Eq.~\eqref{eq:uniform_growth_rates}].
The similar density responses thus occur in systems with different static pair forces and different linear phase relaxation.
Whether a common nonlinear mechanism governs the evolution of the surrounding field remains open.

\section{Conclusions}
\label{sec:conclusions}

Increasing the nonlinear frequency shift $b$ can reduce the mean defect density in the one-dimensional complex
Ginzburg--Landau model with spatial Fourier multiplier $-|k|^\sigma$.
In simulations from random initial conditions, the smallest sampled $b$ with a nonzero time-averaged density generally shifts upward as $\sigma$ increases (Fig.~\ref{fig:density_survey}).
Near $\sigma=2$, the density subsequently increases predominantly with $b$.
Near and above the biharmonic order $\sigma=4$, the initial onset and a subsequent rise become distinguishable.
At the largest orders studied, the density decreases over an intermediate interval of $b$ before rising again.
This two-stage response occurs while the spatially uniform oscillation remains linearly stable to perturbations of every nonzero wave number.

The intensity maps illustrate how the surrounding field changes across the two stages.
At $\sigma=4.8$ and $b=5.33$, extended domains of relatively smooth, reduced intensity persist alongside narrow tracks and irregular patches.
At $b=6.46$, where the mean defect density is higher, fine irregular variations occupy nearly the entire
observation window (Fig.~\ref{fig:patterns_sigma48}).
Persistent tracks also occur at $\sigma=2$.
A distinguishing feature of the intermediate regime at the largest orders is the decrease in the measured defect population together with the persistence of extended smooth domains.

The stationary real-field calculations reveal a systematic change in both the kink profiles and the constrained kink--antikink interaction energies as $\sigma$ increases (Figs.~\ref{fig:stationary_kink_profiles} and~\ref{fig:constrained_pair_energy}).
At $\sigma=2$, the kink approaches the homogeneous state monotonically, and the pair interaction is attractive over the resolved separations.
An overshoot in the kink profile and a repulsive interval in the pair interaction are already present at $\sigma=2.1$.
At $\sigma=3.6$, our numerical scan first resolves both a return of the kink profile below unity after the initial overshoot and a local energy minimum beyond the principal maximum.
With increasing $\sigma$, these features move inward, and the energy minimum becomes more pronounced.

The comparison with the nonlinear-gradient model provides a further test of the relation between static interactions and collective dynamics.
Its stationary real kinks have compact support in their energy density, and their constrained interaction is attractive for $r<\pi$ and vanishes identically for $r\geq\pi$ in the continuum.
Despite the absence of a repulsive interval, this model also exhibits a two-stage defect-density response, accompanied by a change from extended regions of weak intensity modulation to widespread irregular variations (Figs.~\ref{fig:compacton_density} and~\ref{fig:compacton_patterns}).

Taken together, these results show that the presence of static kink--antikink repulsion alone cannot account for the two-stage density response.
The occurrence of qualitatively similar collective behavior in models with different static pair interactions and different linear phase relaxation properties highlights the importance of investigating the coupled evolution of localized defects and their surrounding complex field.

An open question is whether the higher defect density at large $b$ reflects more frequent defect formation, longer defect lifetimes, or both.
Tracking individual defects and the domains in which they form would help distinguish these contributions.
Whether the two stages sharpen into distinct nonequilibrium phase transitions as the system size and observation time increase also remains open.

\vspace{6pt} 

\section*{Funding}
This research was funded by JSPS KAKENHI Grants No. 23K22492, No. 24K00593, and No.~26K07020.

\section*{Data Availability Statement}

\bibliographystyle{unsrtnat}
\bibliography{paper_CGL}

\end{document}